\documentclass[copyright,creativecommons]{eptcs}

\providecommand{\event}{Express/SOS 2026} 
\usepackage{iftex}
\usepackage[utf8]{inputenc}
\usepackage{amssymb, amsmath}
\usepackage{array, caption, booktabs}
\usepackage{stmaryrd}
\usepackage{graphicx} 
\usepackage{semantic}
\usepackage{mathtools}
\usepackage{float}
\usepackage{xspace}
\usepackage{fancyvrb}
\usepackage{listings}
\usepackage{thmtools}
\usepackage{amsthm}
\usepackage{hyperref}
\usepackage{tikz}
\usepackage{xspace}
\usepackage[most]{tcolorbox}
\usepackage{cleveref}

\newcolumntype{L}{>{$}l<{$}} 
\newcolumntype{R}{>{$}r<{$}} 
\newcolumntype{C}{>{$}c<{$}} 

\newcommand{\bind}{\mathbin{>\!\!>\mkern-6mu=}}
\newcommand{\infeshort}[1]{\inference[{\normalsize(#1)}\;\;]}

\newcommand{\encode}[1]{\llbracket #1 \rrbracket}
\newcommand{\Return}{
    \ifmmode
    \mathop{\mathbf{return}}\,%
    \else
    \textbf{return}\xspace%
    \fi
}
\newcommand{\Thunk}{
    \ifmmode
    \mathop{\mathbf{thunk}}\,%
    \else
    \textbf{thunk}\xspace%
    \fi
}
\newcommand{\Force}{
    \ifmmode
    \mathop{\mathbf{force}}\,%
    \else
    \textbf{force}\xspace%
    \fi
}
\newcommand{\picalc}{$\pi$-calculus\xspace}
\newcommand{\lamcalc}{$\lambda$-calculus\xspace}
\newcommand{\cbn}{CBN\xspace}
\newcommand{\cbv}{CBV\xspace}
\newcommand{\cbpv}{CBPV\xspace}
\newcommand{\fout}[2]{\overline{#1} #2}
\newcommand{\bout}[2]{\overline{#1} (#2)}
\newcommand{\ar}[1]{\overset{#1}{\rightarrow}}
\newcommand{\arr}[1]{\overset{#1}{ => }}

\newtheorem{theorem}{Theorem}

\newcommand{\ipi}{$\pi$I-calculus\xspace}

\newcommand{\fn}[1]{\ensuremath{\text{fn}(#1)}}
\newcommand{\bn}[1]{\ensuremath{\text{bn}(#1)}}

\newcommand{\Rel}{\ensuremath{\mathrel{\mathcal{R}}}}

\newcommand{\todo}[2][]{%
    \begin{tcolorbox}[
            enhanced,
            breakable,                 
            colback=green!6,           
            colframe=green!55!black,   
            borderline west={3pt}{0pt}{green!70!black}, 
            boxrule=0.8pt,
            arc=2mm,                   
            left=1em,right=1em,top=0.6em,bottom=0.6em,
            fonttitle=\bfseries,
            title={\if\relax\detokenize{#1}\relax TODO \else #1\fi}
        ]
        #2
    \end{tcolorbox}%
}

\newcommand{\union}{\cup}

\theoremstyle{definition}
\newtheorem{definition}{Definition}[section]

\newtheorem{lemma}{Lemma}[section]

\ifpdf
\usepackage{underscore}         
\usepackage[T1]{fontenc}        
\else
\usepackage{breakurl}           
\fi

\title{Encoding Call-by-Push-Value in the $\pi$-Calculus}
\author{Benjamin Bennetzen
    \institute{Department of Computer Science\\
    Aalborg University\\ Aalborg, Denmark}
    \email{bcb@cs.aau.dk}
    \and
    Hans Hüttel
    \institute{Department of Computer Science\\
    Aalborg University\\ Aalborg, Denmark}
    \email{hans@cs.aau.dk}
    \end{tabular}\\[1em]\begin{tabular}[t]{c} 
    Nikolaj Rossander Kristensen
    \institute{Department of Computer Science\\
    Aalborg University\\ Aalborg, Denmark}
    \email{nrk@cs.aau.dk}
    \and
    Peter Buus Steffensen
    \institute{Department of Computer Science\\
    Aalborg University\\ Aalborg, Denmark}
    \email{psteff19@student.aau.dk}
}

\def\titlerunning{Encoding CBPV in the $\pi$-Calculus}
\def\authorrunning{B. Bennetzen et al.}
\def\copyrightholders{B. Bennetzen, H. Hüttel, N.R. Kristensen \& P.B. Steffensen}

\begin{document}
\maketitle

\begin{abstract}
    We define an encoding of a reduced call-by-push-value
    $\lambda$-calculus (CBPV) into the internal $\pi$-calculus. The
    encoding uses the restricted output discipline of the internal
    $\pi$-calculus
    together with explicit handles for application and return,
    allowing CBPV substitution to be represented by
    name passing and replicated pointer processes. We prove an operational
    correspondence theorem for the encoding: every CBPV reduction
    is simulated by internal reductions of the encoded process, and
    every reduction sequence of an encoded process corresponds, up to
    weak bisimilarity, to a CBPV reduction. We also adapt Gorla’s
    criteria for good encodings to the present setting and show that
    the encoding satisfies compositionality, name invariance,
    operational correspondence, divergence reflection, and success
    sensitiveness. Finally, we compare the encoding with Milner’s
    classical encodings of call-by-value and call-by-name
    $\lambda$-calculi into the $\pi$-calculus. Composing Levy’s
    translations of call-by-value and call-by-name into CBPV with our
    encoding yields processes that are behaviourally close to
    Milner’s direct encodings, while making explicit the additional
    thunk and return structure introduced by CBPV.
\end{abstract}

\section{Introduction}
\label{sec:introduction}
The notions of call-by-value and call-by-name as parameter-passing
mechanisms date back to the setting of ALGOL60 \cite{algol60}. Later,
Plotkin \cite{PLOTKIN1975} gave a detailed account of these two
evaluation strategies in the setting of the untyped
$\lambda$-calculus.

Levy showed \cite{Levy1999,Levy2016} how to define the notion of
call-by-push-value that subsumes both call-by-value and call-by-name
in an enriched version of the $\lambda$-calculus that makes use of the
well-established notion of thunks, which was first used for
implementing call-by-name in ALGOL60, as well as a variation of the
return-construct known from monads that can be used to describe how
values and terms are passed in a computation.

There has also been interest in studying how to reason about
computations that use call-by-push-value. Rizkallah et
al. \cite{rizkallah2018formal} have presented an equational theory, which is
essentially the congruence closure of the reduction relation, and
formalized it in Rocq.

In the setting of process calculi, there has also been a line of work
that studies encodings of the $\lambda$-calculus into a given process
calculus. This began with the seminal work by Milner
\cite{FuncAsProc} who showed that it is straightforward to encode both
call-by-value and call-by-name reduction strategies into the
$\pi$-calculus. Since then, there has been work on understanding the
expressive power of process calculi by using encodings of this kind as
a yardstick. Sangiorgi has shown \cite{Sangiorgi93} that the use of a
higher-order $\pi$-calculus makes the description of the encoding
simpler, and later work has shown that both the asynchronous
$\pi$-calculus \cite{Sangiorgi2019} and the ''internal'' $\pi$-calculus ($\pi$I)
\cite{SANGIORGI1996235} allow for
encodings of the $\lambda$-calculus. In \cite{DURIER20228}, Durier et
al. study which equivalence on $\lambda$-terms is induced by Milner's
encodings, and to this end they make use of the $\pi$I-calculus as
well as the asynchronous $\pi$-calculus.

In the realm of formalizations, Accattoli et al. have given a formal
proof of the correctness of Milner's original encodings
\cite{accattoli2023} using the Abella proof assistant.

This paper makes the following contributions: First, we define an
encoding of call-by-push-value $\lambda$-calculus (\cbpv)
in the internal $\pi$-calculus (\ipi), a restricted
variant of the $\pi$-calculus in which outputs are bound. Second, we
prove the central operational correspondence result for this encoding,
namely soundness and completeness with respect to CBPV reduction.
Third, we show that the encoding satisfies Gorla's criteria for good
encodings, suitably adapted to the present setting. Fourth, we
informally compare
the resulting CBPV to \ipi encoding with Milner's direct encodings of
call-by-value and call-by-name, showing how the variable and
abstraction cases align and where the CBPV translation changes the
shape of the processes.

This paper is a condensed version of a more comprehensive full paper
that includes complete proofs, a preliminary Rocq formalization of the
central soundness argument, and variations of the encoding using the
monadic $\pi$-calculus, asynchronous $\pi$-calculus and local
$\pi$-calculus
\cite{bennetzen2025encodingcallbypushvaluepicalculus}.

The choice of the $\pi$I-calculus originally arose from the
observation that only bound outputs are necessary in an encoding.
However, there are other important benefits of a fundamental nature
that come from this choice. Firstly, the concern of which notion of
bisimulation equivalence to consider (late, early or open) and how to
deal with congruence properties are easily resolved: In the
$\pi$I-calculus, the notions of late, early and open bisimilarity
coincide and are congruence relations.
Secondly, this choice has also made it easier to formalize the
encoding in Rocq, as it simplifies the treatment of $\alpha$-conversion in
the $\pi$-calculus.

Throughout this paper, we use the polyadic variant of the \ipi, where
outputs can send tuples of names.
This is a straightforward generalization of the monadic variation,
where processes are allowed to send and receive tuples of names.
This is done out of convenience to allow for more compact
encodings, as it avoids the need for intermediate channels to
sequentially transmit multiple names.
When we refer to the \ipi in this paper, we mean the polyadic variant
unless otherwise specified.

The paper is structured as follows.
In \autoref{sec:cbv-cbn}, we recall the call-by-value and
call-by-name variants of the $\lambda$-calculus.
In \autoref{sec:cbpv}, we introduce the call-by-push-value
$\lambda$-calculus and its encodings of call-by-value and call-by-name.
In \autoref{sec:ipi}, we present the internal $\pi$-calculus
and explain why it is a suitable target calculus for our encoding.
In \autoref{sec:encoding}, we define the encoding of CBPV in the
internal $\pi$-calculus and prove the central soundness and completeness
results.
In \autoref{sec:gorla}, we discuss the encoding with respect to Gorla's
criteria for good encodings, and in \autoref{sec:milner}, we compare it
with Milner's original encodings of call-by-value and call-by-name.
Finally, \autoref{sec:conclusion} concludes and outlines directions for
future work.

\section{Call-by-value and call-by-name}\label{sec:cbv-cbn}
In this section we give an introduction to the call-by-value
(CBV) and call-by-name (CBN) paradigms of the $\lambda$-calculus.
This serves as motivation for why one would want to use a calculus
that encompasses both of these paradigms.

We first present the notions of call-by-value (CBV) and call-by-name
(CBN), as they appear in the $\lambda$-calculus.

The syntax and semantics for the CBN $\lambda$-calculus can be seen in
\autoref{def:syntax_CBN}, and the syntax and semantics of the CBV
$\lambda$-calculus can be seen in \autoref{def:syntax_CBV} \cite{PLOTKIN1975}.

\begin{definition}[Syntax and semantics of CBN]
    \label{def:syntax_CBN}
    \begin{align*}
        M,N & ::=  x \ | \ M \ N \ | \lambda x.M \\ \\
        \infeshort{Sub}
        {M \rightarrow M'}
        {M \ N \rightarrow M' \ N}
        &  \  \ \  \infeshort{App}
        {}
        {(\lambda x.M) \ N \rightarrow M \{N /x \}}
    \end{align*}
\end{definition}

\begin{definition}[Syntax and semantics of CBV]
    \label{def:syntax_CBV}
    \begin{align*}
        M,N & ::=  V \ | \ M \ N \ \\
        V & ::=  x \ | \ \lambda x. M \ \\ \\
        \infeshort{Sub}
        {M \rightarrow M'}
        {M \ N \rightarrow M' \ N}
        &  \  \ \
        \infeshort{Obj}
        {M \ \rightarrow M'}
        {V \ M \rightarrow V \ M'}
    \end{align*}
    \begin{align*}
        \infeshort{App}
        {}
        {(\lambda x.M) \ V \rightarrow M \{V /x \}}
    \end{align*}
\end{definition}

The main difference between CBV and CBN appears in the case where the
argument of an application is evaluated. While their expressive power
is the same, their termination capabilities are not. In CBV the
argument is evaluated before we perform the substitution, whereas
with CBN it uses a lazy evaluation, that only evaluates the expression
when it is needed. This results in CBN and CBV having different
termination for some expressions. An example of this is the $\lambda$-term
$(\lambda x . y)((\lambda z . z z)(\lambda z . z z))$.
Under the \cbn semantics one can use application directly
$(\lambda x . y)((\lambda z . z z)(\lambda z . z z)) \to y$.
However, under the \cbv semantics, one has to perform object reduction first.

\[
    \infeshort{Obj}
    {
        \infeshort{App}
        {}
        {((\lambda z . z z)(\lambda z . z z)) \to ((\lambda z . z
        z)(\lambda z . z z))}
    }
    {(\lambda x . y)((\lambda z . z z)(\lambda z . z z)) \to
    (\lambda x . y)((\lambda z . z z)(\lambda z . z z))}
\]

One can rewrite the $\lambda$-term, such that it also terminates
under the \cbv semantics
by writing arguments $M$ as thunks $\lambda x . M$
where $x$ does not occur free in $M$.
This delays the computation until needed, at which point one supplies
a bogus argument,
forcing the computation inside the thunk.
Rewriting in this way one can again use application directly
$(\lambda x . y)(\lambda ((\lambda z . z z)(\lambda z . z z))) \to y$.
In this way one can essentially encode \cbn semantics in \cbv.
However, going the other way is a little more challenging,
further using thunks will not work,
instead one can use continuations. \cite{PLOTKIN1975}

This motivates the call-by-push-value $\lambda$-calculus, which adds
the necessary language constructs
to represent both the \cbn and \cbv reduction strategies in an elegant way.

\section{The call-by-push-value $\lambda$-calculus}\label{sec:cbpv}
Call-by-push-value $\lambda$-calculus (CBPV) was introduced in
\cite{Levy1999}, and is a $\lambda$-calculus that encompasses both CBV
and CBN. For the purposes of this paper, we use a reduced syntax of
CBPV, that is still expressive enough to encode both the CBV, and the
CBN $\lambda$-calculus elegantly. The syntax of this language, which we will
refer to as CBPV, is shown in \autoref{def:syntax-CBPV}. Note that unlike the
original version of CBPV from \cite{Levy1999}, the version considered
here is untyped.

\begin{definition}[Syntax of CBPV]
    \label{def:syntax-CBPV}
    \begin{align*}
        M,N & ::=  V \ | \  \lambda x.M \ | \   M \ V \ | \
        \textbf{force} \ V \ | \   \textbf{return} \ V \ | \   M
        \ \bind \lambda x.N \\
        V & ::=  x
        \ | \ \textbf{thunk } M
    \end{align*}
\end{definition}

Just like \cbv, \cbpv distinguishes between expressions
$M,N \in \textbf{Expr}$ and values $V \in \textbf{Val}$. We
let $Var$ denote the countably infinite set of all
variables, where $x,y,z,\dots \in Var$. The binders of CBPV are
$\lambda x.M$ that binds $x$ in $M$ and $M \ \bind \lambda x.N$ that
binds $x$ in $N$. We define substitution, free variables and bound
variables in the usual way.

Our reduction semantics is shown in \autoref{def:semantics_CBPV}. It
is inspired by that of \cite{RGZ2018}, though we omit the use of an
unrolling function. This would unroll a term such as
"$\textbf{letrec } x = \lambda y.y \textbf{ in } N$". We do not need
this, as we do not have mutually recursive aliasing, which would require
the unroll operation.

\begin{definition}[Reduction semantics of CBPV]
    \label{def:semantics_CBPV}
    \begin{align*}
        &\infeshort{Bind-1}
        {}
        {\textbf{return } V \bind \lambda x.N \rightarrow N \{V / x \}}
        & &\  \ \
        \infeshort{Bind-2}
        {M \rightarrow M'}
        {M \bind \lambda x.N \rightarrow M' \bind \lambda x.N} \\ \\
        & \infeshort{App-1}
        {}
        {(\lambda x.M) \ V \rightarrow M \{V / x \} }
        && \  \ \
        \infeshort{App-2}
        {M \rightarrow M'}
        {M \ V \rightarrow M' \ V}
    \end{align*}
    \begin{equation*}
        \infeshort{Force}
        {}
        {\textbf{force }(\textbf{thunk } M) \rightarrow M}
    \end{equation*}
\end{definition}

We write $M \Mapsto N$ for the reflexive and transitive closure of
$\rightarrow$. That is, $M \Mapsto N$ holds whenever $N$ can be
reached from $M$ in a finite number of \cbpv reduction steps.

We now recall Levy's encodings of \cbv and \cbn in \cbpv
\cite{Levy1999}. The two encodings use the same \cbpv constructs, but
in different ways. In the \cbv encoding, computations are sequenced
explicitly using $\Return$ and $\bind$, so the argument of an
application is evaluated before the function is applied. We use
$\mathcal{V}\encode{ }$ to denote the encoding of \cbv to \cbpv.

\begin{definition}[Encoding CBV to CBPV]
    \label{def:encode-CBV-CBPV}
    \begin{align*}
        \mathcal{V}\encode{x}  & = \Return x \\
        \mathcal{V}\encode{ \lambda x.M}  & = \Return \Thunk \lambda
        x.\mathcal{V}\encode{M} \\
        \mathcal{V}\encode{M \ N}  &= (\mathcal{V}\encode{M} \bind
        (\lambda f. \mathcal{V}\encode{N} \bind \lambda x.(\Force f) \ x))
    \end{align*}
\end{definition}

In the \cbn encoding, evaluation is delayed instead. Variables are
encoded as $\Force x$, so the computation associated with a variable
is forced only when the variable is used. In an application, the argument
is wrapped in a thunk before it is passed to the function. We use
$\mathcal{N}\encode{}$ to denote the encoding from \cbn to \cbpv.

\begin{definition}[Encoding CBN to CBPV]\label{def:encode-CBN-CBPV}
    \begin{align*}
        \mathcal{N}\encode{x}  & = \Force x \\
        \mathcal{N}\encode{ \lambda x.M}  & = \lambda
        x.\mathcal{N}\encode{M} \\
        \mathcal{N}\encode{M \ N}  &= \mathcal{N}\encode{M} \ (\Thunk
        \mathcal{N}\encode{N})
    \end{align*}
\end{definition}

Together, these two encodings make precise the informal observations
from the previous section. For the term
$(\lambda x.y)((\lambda z.z z)(\lambda z.z z))$, the encoded argument
must still be evaluated in the \cbv encoding before the body of the
abstraction can be reached.

In the \cbn encoding, the same argument is passed as a thunk.  The
application of $(\lambda x.y)$ therefore substitutes a delayed
computation for $x$, and since $x$ does not occur in $y$, the
divergent argument is never forced.  The difference between \cbv and
\cbn is therefore represented in \cbpv by the interaction between
$\Thunk$, $\Force$, $\Return$, and $\bind$.

\section{The Internal $\pi$-Calculus}\label{sec:ipi}
In this section we
will introduce the \ipi, \cite{sangiorgi1995pii} and discuss the
motivations behind using to encode \cbpv.

The \picalc is a process calculus that can be seen as an extension to
calculus of communicating systems (CCS) where names can be passed
around, permitting the description of mobile systems. One can view
\ipi as a variation of the \picalc where free outputs have been
removed and substitution replaced with alpha-conversion, or as a
variation of CCS where alpha-conversion has been added. According to
Sangiorgi the motivating factor in the creation of \ipi was to
investigate calculi that lie somewhere in between the \picalc and CCS.
Calculi that might be as expressive as the \picalc,
while still having the simplistic theory CCS. In what follows, we will
highlight how
the \ipi simplifies much of the theory of the \picalc, which
secondarily should help emphasize the reasoning behind using the \ipi
to encode \cbpv. The expressive power of \ipi should hopefully
become self-evident throughout the paper.

Conceptually, processes in the \ipi may be understood as
independent agents
that interact by synchronising on names.
For example, $a(x).P$ is the process that can receive a name on
the channel $a$,
and then continue as $P$,
while the process $\bout{a}{b}.Q$ is the process that can send a
private name $b$ on the channel $a$
and then continue as $Q$.
Consider the process
\[
    a(x).P \mid (\nu b)\bout{a}{b}.Q
\]
this represents two sub-processes that can communicate on $a$,
after which the receiver may continue using the received name.
The crucial restriction in the \ipi is that outputs are bound,
meaning the name being sent is not a freely available external name,
but one whose scope is controlled by the process.
Replication gives rise to persistent behaviour.
For instance, $!a(x).P$ is the process that can receive a name on the
channel $a$
arbitrarily many times,
each time producing a copy of the continuation $P$
with the received name bound to $x$.
Links $x \to y$ provide a primitive form of forwarding,
a process trying to interact on $x$ can instead interact with a
process on $y$,
one might also think of it as a way to express renamings of names.

The choice of bisimulation in the \picalc is to a large extent
arbitrary. Many distinct definitions have been proposed including
early-, late-, and open-bisimulation. Each reflecting subtle
differences in how input actions and substitutions are handled.
Furthermore, most bisimulations for the \picalc are not a
congruence. However, in the case of the \ipi, this ambiguity
disappears. Due to the duality of input and output actions,
distinctions between early-, late-, and open-bisimulation collapse, and
the definitions for them coincide. Even better, this definition of a
bisimulation forms a congruence, making it a conceptually
cleaner choice.

Another reasoning for the choice of using \ipi to encode \cbpv in,
was that we realised, while encoding \cbpv to the \picalc, that free
outputs was not necessary. Since \ipi is a smaller calculus, since it
has just removed free output, it is a strictly stronger result to
encode it to \ipi than to the standard \picalc.

The set of processes $\textbf{Proc}$ denotes the set of processes
built from the formation rules in \autoref{def:syntax-pi}, where
$a,b,c,x,y,z \dots \in \textbf{Names}$, a countably infinite
set of names.
The \ipi as it was originally presented by Sangiorgi in
\cite{sangiorgi1995pii}, differs slightly to what we present here, as
we have opted to use replication and links rather than
constant application.
Had we chosen to use constant application, the constants we would
need to encode CBPV would simply be replication and links. As such,
for our purpose, one might simply embed these constants into the
calculus itself. This seemed reasonable, especially since replication
is a well established alternative to constant application in other
variations of the \picalc. We note that $(\Vec{x})$ refers to a list
of names, meaning $(\Vec{x}) = (x_1,x_2, \dots, x_n)$, and use
$\Vec{x}_1$ to denote the first element in the list, and $\Vec{x}_n$
to be the last.

\begin{definition}[Syntax of \ipi]\label{def:syntax-pi}
    \begin{align*}
        P, Q \ ::= \ a(\Vec{x}).P \ | \ \bout{a}{\Vec{x}}.P \ |
        \ (\nu x) P \ | \ !P \ | \ x -> y \ | \ P|Q \ | \ 0
    \end{align*}
\end{definition}

By abuse of notation, we will usually remove any $0$ suffix, which
means that $\bout{a}{x}$ should be read as $\bout{a}{x}.0$. In a
similar manner we also omit parallel $0$'s, so $P \ | \ 0$ will be
written as $P$.  Lastly, we may also write $(\nu a, b)P$ to mean
$(\nu a)(\nu b)P$.  We define the notion of substitution
($\{x / y \}$), the sets of bound names ($\text{bn}$) and free names
($\text{fn}$), subjects and objects in the usual way. We define names
($n(P)$) as the union of bound names and free names in $P$.

We present a labelled transition semantics, where transitions are of
the form $P \ar{\mu} P'$.
Labels $\mu \in \textbf{Action}$ are defined in
\autoref{def:actions}, and the set of valid transitions is given by
the transition rules in \autoref{def:semantics-pi}.
For the sake of brevity, the symmetric versions of the (Com), (Par)
and (Close) rules have been omitted.
We denote the dual of an action $\mu$ by $\overline{\mu}$,
$\overline{a(\Vec{x})} = \bout{a}{\Vec{x}}$,
$\overline{\bout{a}{\Vec{x}}} = a(\Vec{x})$, and
$\overline{\tau} = \tau$.
The actions represent the observable behaviours of processes:
$a(\Vec{x})$ represents an input action where a process can receive a
tuple of names on channel $a$,
$\bout{a}{\Vec{x}}$ represents an output action where a process can
send a tuple of names on channel $a$, and $\tau$
represents an internal, unobservable action resulting from
communication between parallel processes.

\begin{definition}[Actions in the \ipi]\label{def:actions}
    \begin{align*}
        \mu & ::=  \bout{a}{\Vec{x}}\ | \ a(\Vec{x}) \ | \ \tau
    \end{align*}
\end{definition}

\begin{definition}
    [Labeled transition semantics for the \ipi]\label{def:semantics-pi}
    \begin{equation*}
        \begin{array}{c c}
            \infeshort{In}{}{a(\Vec{x}).P \ar{a(\Vec{x})} P}
            &
            \infeshort{Out}{}{\fout{a}{(\Vec{x})}.P
            \ar{\fout{a}{(\Vec{x})}} P}
            \\ \\
            \multicolumn{2}{c}{
                \infeshort{Par}
                {P \ar{\mu} P'}
                {P \ | \ Q \ar{\mu} P' \ | \ Q}
                \bn{\mu} \cap \fn{Q} = \emptyset
            }
            \\ \\
            \multicolumn{2}{c}{
                \infeshort{Com}
                {P \ar{\mu} P'  \quad Q \ar{\overline{\mu}} Q'}
                { P \ | \ Q \ar{\tau} (\nu \Vec{x}) (P' \ | \ Q')}
                \mu \neq \tau, \Vec{x} = \bn{\mu}
            }
            \\ \\
            \multicolumn{2}{c}{
                \infeshort{Res}
                {P \ar{\mu} P'}
                {(\nu \Vec{x})P \ar{\mu} (\nu \Vec{x})P'}
                \Vec{x} \cap n(\mu) = \emptyset
            }
            \\ \\
            \multicolumn{2}{c}{
                \infeshort{Link}
                {x -> y \ |
                    \ x(\Vec{a}).\fout{y}{(\Vec{b})}.(b_1 ->
                        a_1 \ | \ \dots \ | \ b_n
                        -> a_n
                )\ar{\mu} P'}
                {x -> y \ar{\mu} P'}
            }
            \\ \\
            \infeshort{Rep}
            {P  \ | \  !P \ar{\mu} P'}
            {!P \ar{\mu} P'}
            &
            \infeshort{Alpha}
            {P \equiv_\alpha Q  \ \ \ Q \ar{\mu} P'}
            { P  \ar{\mu} P'}
        \end{array}
    \end{equation*}
\end{definition}

Compared to the \picalc with which some
readers may be more familiar, an interesting aspect about the \ipi is
that communication is now an agreement on the choice of name. By this
we mean an output action cannot simply send a name to be used in a
substitution in another process, in fact as some might have noticed,
there is no substitution. Instead, as seen in the (Alpha) rule, alpha
conversion can be used to make processes agree on a name. The
processes $a(x).x(u)$ and $\bout{a}{y}.\bout{y}{v}$ can communicate,
by using the (Alpha) and (Com) rules to agree on a name. By alpha
converting both $x$ and $y$ to the name $z$, one gets the process
$(\nu z) (z(u) \ | \ \bout{z}{v})$.

Another rule that stands out is the (Link) rule. The idea behind a
link is that when you send a name to a link, a pointer to the
received name is sent. Some readers may find the recursive definition
easier to understand $x -> y \stackrel{\text{def}}{=}
!x(\Vec{a}).\bout{y}{\Vec{b}}.(b_1 -> a_1 \ | \ \dots \ | \ b_n -> a_n)$.
We require the arrity of $\Vec{a}$ and $\Vec{b}$ to be the same.

We will write $\Rightarrow$ as the transitive and reflexive closure of
$\ar{\tau}$, and write $P \arr{\mu} P'$ to mean $P => Q \ar{\mu} Q'
=> P'$. 

A useful definition is that of barbs.
The notion of processes having no outgoing barbs will come up
once we present \autoref{the:opcop}.

\begin{definition}[Barbs]
    Let $P$ be a process. We say that $P$ has an outgoing barb on $a$,
    written $P \downarrow_{\overline{a}}$,
    if $P$ can immediately perform an output action on the channel $a$.
    That is, there exist names $\vec{x}$ and a process $P'$ such that
    $P \xrightarrow{\overline{a}(\vec{x})} P'$.

    Similarly, we say that $P$ has an incoming barb on $a$,
    written $P \downarrow_a$,
    if $P$ can immediately perform an input action on the channel $a$.
    That is, there exist names $\vec{x}$ and a process $P'$ such that
    $P \xrightarrow{a(\vec{x})} P'$.

    We say that $P$ has no outgoing (incoming) barbs if
    $\forall a . \neg P \downarrow_{\overline{a}}$
    ($\forall a . \neg P \downarrow_{a}$).
\end{definition}

In the variation of the \ipi used in this paper, as well as the \ipi in general,
early, late, and open bisimilarity
coincide, and bisimilarity is a congruence  \cite{SANGIORGI1996235}.
This removes one of the
usual choices involved in selecting a behavioural equivalence for the
target calculus.
We opt to use weak bisimulation as it abstracts from internal
computation steps. Since
one CBPV reduction may be simulated by several internal
$\tau$-transitions in the \ipi, we compare processes by
allowing such internal steps before and after observable actions. The
observable actions are the process barbs, namely its externally
visible communication capabilities.

\begin{definition}[Weak bisimulation]
    A symmetric relation $\Rel$ on \ipi processes is a weak
    bisimulation if $P \Rel Q$ implies:
    \begin{itemize}
        \item whenever $P => P'$, there exists a $Q'$ s.t. $Q => Q'$
            and $P' \Rel Q'$.
        \item whenever $P \arr{\mu} P'$, where $\mu \neq \tau$ and
            $\bn{\mu} \cap \fn{Q} = \emptyset$, there exists a $Q'$
            s.t. $Q \arr{\mu} Q'$ and $P' \Rel Q'$.
    \end{itemize}

    We say that two processes $P$ and $Q$ are weakly bisimilar,
    written $P \approx Q$, if $P \Rel Q$, for some weak
    bisimulation $\Rel$.
\end{definition}

We will use some bisimilarity laws to rewrite processes while
preserving bisimilarity. The rules relevant to this paper are
presented in \autoref{lem:rewrite}; they serve both to highlight the
interesting aspects of processes and to justify the use of
appropriate lemmas.

\begin{lemma}[Bisimilarity laws]
    \begin{equation*}
        \begin{array}{c}
            (\nu x)(P \ | \ Q) \approx P \ | \ (\nu x) Q  \quad
            \text{if } x \notin \fn{P} \\ \\
            (\nu x)0 \approx 0 \\ \\
            (\nu y)(!y(x).P) \approx 0 \\ \\
            (\nu y)(\fout{y}{x}.P) \approx 0 \\ \\
            (\nu y)(\nu x) P \approx (\nu x)(\nu y) P\\ \\
            (\nu x)(P \mid (x \to y)) \approx  P\{y/x\}
            \quad \text{if } y \notin \fn{P} \\

        \end{array}
    \end{equation*}
    \label{lem:rewrite}
\end{lemma}
We have omitted the proofs of the bisimilarity laws and instead refer
to \cite{sangiorgi2003pi}, as they are straightforward to prove.

Another calculus in which the bisimulation choice becomes clear, is
with the asynchronous $\pi$-calculus (A$\pi$), where ground, late and
open bisimulation coincide. \cite{sangiorgi2003pi} In fact for many
of the arguments made for $\pi$I, analogous arguments can be made for
A$\pi$. However, we argue that $\pi$I is better suited to work with
de Bruijn indices \cite{DeBruijn1972}, and formalizations where they
are used. De Bruijn indices are a well known way to formalize binders
in proof assistants such as Rocq. They work by replacing bound occurrences
of names with indices pointing to the binder that they are
referencing. To handle free occurrences, various alterations exist; in
the locally nameless approach free occurrences are still represented
with names. As such, the process $a(x).x(y).x(z) |
\bout{a}{x}.\bout{x}{y}.\bout{x}{z}$, can be represented in a locally
nameless manner as $a().0().1() | \bout{a}{}.\bout{0}{}.\bout{1}{}$.
An advantage of the de Bruijn indices is that alpha equivalence comes
for free, in the sense that two alpha equivalent terms must also be
syntactically equivalent. This plays very nicely with $\pi$I as
communication is based on being able to find an agreement using the
(Alpha) rule, and by extension alpha conversion. It turns out that
when using de Bruijn indices the (Alpha) rule becomes redundant and
communication between two processes only occurs if they agree on a
syntactic level. This may sound like one loses some expressive power,
as one cannot simply use alpha conversion to make processes agree on
a name. However, when using de Bruijn indices one has to keep track
of indices and correct them when certain transitions occur, by doing
this alpha equivalent terms will always agree. Another benefit of
$\pi$I in this regard is that it does not use substitution, as this
further complicates this tracking of indices. To summarize, $\pi$I is
well suited for the use of de Bruijn indices exactly because it
relies on alpha conversion and not substitution, two things that
cannot be said about A$\pi$.

\section{Encoding CBPV in the \ipi}\label{sec:encoding}
With the \ipi introduced, we will proceed by encoding \cbpv in the \ipi,
as seen in \autoref{def:ipi-encoding}. Since the polyadic \ipi can
easily be encoded in the monadic \ipi without loss of generality
\cite{sangiorgi1995pii}, we gain an encoding in the monadic \ipi for
free.

\begin{definition}[Encoding of \cbpv in \ipi]
    For two distinct names $u,r$ and a \cbpv term $M$, where $u,r
    \notin n(M) \union \{x,y\}$ the encoding of $M$ in the \ipi is defined as:
    \label{def:ipi-encoding}
    \begin{align*}
        \encode{\lambda x.M}^r_u &=
        \fout{u}{(e)}.e(u,r,x).\encode{M}_u^r & e \notin \fn{M}
        \\
        \encode{M \ V}^r_u &= (\nu a,b,c,d)( \\
            &\qquad a(e).c(x).\fout{e}{(u',r',x')} \\
            &\qquad \quad . (u' -> u \mid r' -> r \mid x' -> x) \\
            &\qquad\mid \encode{M}_a^b \\ &\qquad\mid \encode{V}_c^d \\
        &\quad )
        & a,b,c,d \notin \fn{M} \union \fn{V} \\
        \encode{\Force V}^r_u &= (\nu a, b)(\encode{V}_a^b \ |
        \ a(y).\fout{y}{(u',r')}.(u' -> u | r' -> r ) ) & a,b
        \notin \fn{V}
        \\
        \encode{\Return V}_u^r &= \encode{V}_r^u
        \\
        \encode{M \bind \lambda x.N}_u^r &= (\nu a, b)(\encode{M}_a^b
        \ | \ b(x).\encode{N}_u^r) & a,b \notin \fn{M} \union \fn{N}
        \\
        \encode{V}_u^r &= (\fout{u}{(y)}.\encode{y := V}) & y
        \notin \fn{V}
        \\
        \encode{y := x} &= !y(u,r).\fout{x}{(u',r')}.(u' -> u
        | r' -> r )
        \\
        \encode{y := \Thunk M} &= !y(u,r).\encode{M}_u^r
    \end{align*}

\end{definition}
The encoding works by simulating each reduction in \cbpv, with
multiple communications in the \ipi. The main difference between the
two calculi is that in \cbpv you can substitute whole values, while
in \ipi, you can only agree on names. Therefore, to simulate the
substitution of a value, we use "pointers", which can be seen with
the notation $\encode{y := V}$. One way to understand this is to see that
the name $y$ becomes a name that gives access to a process that can
simulate $V$. We utilize two handles, as there are two different
constructs in \cbpv that can substitute, namely application and
binding, and in the \ipi, we need to be able to distinguish between
the two. Therefore, $u$ is used for applications, and $r$ is the
return handle, used for binding. Notably, $\encode{y:=x}$ is encoded
as a way to send a force to the name of the variable, whereas
$\encode{y := \Thunk M}$ is encoded as a replication of the encoding
of M. The intuition is that a force will unlock one copy of the
encoding of M.

A small example to help the reader gain intuition behind the
encoding, we look at the encoding of $\Force \Thunk M$. If we encode
this, we gain the following process:

\begin{align*}
    \encode{\Force \Thunk M}_u^r &= \ \ (\nu a,b)
    (\fout{a}{(y)}.!y(u,r).\encode{M}_u^r \ |
    \ a(y).\fout{y}{(u',r')}.(u' -> u | r' -> r ) ) \\
    & ->^\tau (\nu a,b)(\nu y) (!y(u,r).\encode{M}_u^r \ |
    \ \fout{y}{(u',r')}.(u' -> u | r' -> r ) )\\
    &->^\tau (\nu a,b)(\nu y) (\nu u', r')(!y(u,r).\encode{M}_u^r \ | \
    \encode{M}_{u'}^{r'} \ | \ (u' -> u | r' -> r ) ) \\
    &\approx \ \ (\nu u',r')(\encode{M}_{u'}^{r'} \ | \ (u' -> u
    | r' -> r ) ) \\
\end{align*}

The difference between the encoding of $M$ and what we reduce down
to is essentially that the handles $u$ and $r$ in $M$ have been
replaced with $u'$ and $r'$ but, through the links, these can be
used to communicate on $u$ and $r$.
In the \ipi, multiple reduction paths may exist, and different
reductions can be applied at different times, leading to
variation in
the sequence of computational steps.  Despite this
non-determinism in
reduction, our encoding satisfies a confluence property: all
reduction paths ultimately lead to the same result (up to multiple
unfoldings of replications and links). In fact, at any given
moment only a single reduction
path is possible in our encoding, just like in the \cbpv semantics
(again, up to multiple unfoldings of replication and links).
As an example of this, in the reduction of the encoding of
$\Force \Thunk M$, the only other derivations for the transitions
are extra unfoldings of the replication $!y(u,r).\encode{M}_u^r$,
which can be removed using bisimilarity laws.

Our encoding has an operational correspondence with the original
terms in \cbpv.

\begin{theorem}[Operational Correspondence]\label{the:opcop}
    Let $M,N$ be terms in \cbpv,
    $P,P'$ be processes in the \ipi,
    and $u, r$ be distinct names s.t. $u, r \notin FV(M) \cup FV(N)$.
    Then:
    \begin{enumerate}
        \item \label{sound} (Soundness) if $M -> N$ then $\exists
            P. \encode{M}_u^r => P$ and $P
            \approx \encode{N}_u^r$.
        \item \label{complete}  (Completeness)  $\forall P. $ If
            $ \encode{M}_u^r => P$, then
            $\exists N,P'.P => P'$ and $P' \approx
            \encode{N}_u^r$, and $M
            \Mapsto  N$.  Furthermore, if $P \neq P'$ then
            $\forall a  . \neg P \downarrow_{\overline{a}} \land
            \neg P \downarrow_{a}$.
    \end{enumerate}

\end{theorem}
\autoref{the:opcop} expresses that the encoding is both sound
\eqref{sound} and complete \eqref{complete}.
The keen reader may notice that our notions of soundness and
completeness
are swapped compared to some parts of the literature.
We use the term soundness to denote that every reduction of a \cbpv term
is simulated by reductions of its encoding.
Conversely, we use completeness to denote that every reduction sequence
of an encoded process leads to a process, which matches a reduction
between \cbpv terms. We note that completeness does not require a 1-to-1
correspondence between
transitions in \cbpv and the \ipi, but rather that each step in \cbpv
can be matched
by some number of steps in the \ipi encoding.

Further, we also require from our notion of completeness,
that any intermediate process has no barbs, but can only
perform internal reduction steps until it reaches a process that is
bisimilar to an encoding of a term.

\subsection{Proving soundness and completeness}
In this section we sketch the proof of \autoref{the:opcop}.
The proof of soundness is done by induction on the reduction $M \to N$,
where we will highlight the case of (App-1) and outline the rest.
The proof of completeness is done by induction on the structure
of an encoded term $M$; similarly, we also highlight a case here,
namely application, and outline the rest. For a full proof we refer to
\cite{bennetzen2025encodingcallbypushvaluepicalculus}.

Essential to the proof is a substitution lemma that
explains how substitution of values in CBPV is mirrored as name
substitution in the \ipi.

\begin{lemma}[Substitution]\label{lem:value-encoding1}
    Let $M$ be a \cbpv term, $V$ a value, $x$ a variable, and $u,r$
    distinct names.
    Then:
    \[
        \encode{M \{ V / x \}}_u^r \approx (\nu y)(\encode{M}_u^r \{
        y /x \} | \encode{y := V})
    \]
\end{lemma}

\begin{proof}[Proof of \autoref{lem:value-encoding1}]
    using induction on the structure of $M$ and makes use of the
    "up-to-bisimilarity" technique, using the bisimilarity laws
    presented in \Cref{lem:rewrite}, and in particular that one can
    move the restriction $(\nu y)$
    inside $M$ while still maintaining bisimilarity with the encoding
    of $M \{y / x\}$. Similarly, $\encode{y := V}$ can also be moved further
    inside $M$ while maintaining bisimilarity,
    however this is not nearly as straightforward;
    it is explained in full in
    \cite{bennetzen2025encodingcallbypushvaluepicalculus}.
    The proof then comes down to the base case
    where $M = x$, which can be proven as a simple bisimilarity.
\end{proof}

\begin{proof}[Proof of soundness \eqref{sound}]
    The proof of soundness, \eqref{sound},
    uses induction on the reduction $M \rightarrow N$. This means
    that for each rule with
    which $M \rightarrow N$ can be concluded, we need to show
    that \eqref{sound}
    holds. We look at the case for the (App-1)-rule, and provide
    sketches for the remaining cases.

    For the (App-1)-rule, we have:
    \begin{align*}
        \infeshort{App-1}
        {}
        {(\lambda x.M) \ V \rightarrow M \{V / x \} }
    \end{align*}

    For \eqref{sound} to hold, it must be the case that
    $\encode{(\lambda x.M) \ V}_u^r$ can reduce to a process that is
    bisimilar to $\encode{M  \{V / x\}}_u^r$.

    We begin by unfolding the encoding:
    \begin{align*}
        \encode{(\lambda x.M) \ V}_u^r = &(\nu a, b, c,
        d)(a(e).c(x).\fout{e}{(u',r',x')}. (u' -> u | r' -> r | x' ->
            x) \\ & |
            \ \fout{a}{(e)}.e(u',r',x).\encode{M}_{u'}^{r'}\  |
        \ \encode{V}_c^d)
    \end{align*}

    From this, we get the following reduction:
    \begin{align*}
        & (\nu a, b, c, d)(a(e).c(x).\fout{e}{(u',r',x')}.
            (u' -> u | r' -> r | x' -> x) \\ & |
        \ \fout{a}{(e)}.e(u',r',x).\encode{M}_{u'}^{r'}\  | \ \encode{V}_c^d) \\
        ->^\tau & (\nu e)(\nu a, b, c, d)(c(x).\fout{e}{(u',r',x')}.
            (u' -> u | r' -> r | x' -> x) \\ & |
        \ \ e(u',r',x).\encode{M}_{u'}^{r'}\  | \ \encode{V}_c^d)
        \\
        ->^\tau & (\nu e)(\nu y)(\nu a, b, c,
        d)(\fout{e}{(u',r',x')}. (u' -> u | r' -> r | x' -> y) \\ & |
        \ \ e(u',r',x).\encode{M}_{u'}^{r'}\  | \ \encode{y := V}) \\
        ->^\tau & (\nu e)(\nu y)(\nu u',r',x')(\nu a, b, c, d)((u' ->
            u | r' -> r | x' -> y) \\ & | \ \ \encode{M}_u^r \{ u' / u,
        r'/r, x'/x \}  \  | \ \encode{y := V})
    \end{align*}

    We now prove that
    \begin{align*}
        & (\nu e)(\nu y)(\nu u',r',x')(\nu a, b, c, d) \\
        & \quad((u' -> u | r' ->
            r | x' -> y) \ |  \ \encode{M}_u^r \{ u' / u, r'/r, x'/x \}
        \  | \ \encode{y := V}) \\
        & \approx \encode{M \{V / x \}}_u^r
    \end{align*}
    We prove this bisimilarity using up-to-bisimilarity. First,
    we can remove the restriction $(\nu a,b,c,d)$ and $(\nu e)$
    using the bisimilarity laws, as there are no longer any occurrences
    of $a$, $b$, $c$, $d$ or $e$.
    \begin{align*}
        (\nu e)(\nu y)(\nu u',r',x')(\nu a, b, c, d)((u' -> u | r' ->
            r | x' -> y) \ |  \ \encode{M}_u^r \{ u' / u, r'/r, x'/x \}
        \  | \ \encode{y := V}) \\ \approx (\nu y)(\nu u',r',x')((u'
            -> u | r' -> r | x' -> y) \ |  \ \encode{M}_u^r \{ u' / u,
        r'/r, x'/x \}  \  | \ \encode{y := V})
    \end{align*}
    We now use the bisimilarity laws, to replace the links with
    substitutions:
    \begin{align*}
        (\nu y)(\nu u',r',x')((u' -> u | r' -> r | x' -> y) \ |
            \ \encode{M}_u^r \{ u' / u, r'/r, x'/x \}  \  |
        \ \encode{y := V}) \\
        \approx (\nu y) (\encode{M}_u^r \{y/x \}  \  |
        \ \encode{y := V})
    \end{align*}

    We use \autoref{lem:value-encoding1} to conclude the following:
    \begin{align*}
        (\nu y)(\encode{M}_u^r \{y / x \} \ | \ \encode{y :=
        V})  \approx
        \encode{M \{V / x \}}_u^r
    \end{align*}

    With this, we have shown that we can match the reduction in \cbpv
    with 4 reductions in the \ipi, and therefore proved \eqref{sound},
    when the reduction is concluded using the (App-1)-rule.

    For the (Bind-1)-rule, where $\Return V \bind \lambda x.N \rightarrow
    N \{V/x\}$, we unfold the encoding of the bind and return constructs.
    The encoding of $\Return V \bind \lambda x.N$ is:
    \begin{align*}
        \encode{\Return V \bind \lambda x.N}_u^r = &(\nu a,
        b)(\encode{\Return V}_a^b \ | \ b(x).\encode{N}_u^r) \\
        = &(\nu a, b)(\encode{V}_b^a \ | \ b(x).\encode{N}_u^r)
    \end{align*}
    This reduces via communication on channel $b$ to a process where $V$
    is substituted for $x$ in $N$. We then apply
    \autoref{lem:value-encoding1} to show that the resulting process is
    bisimilar to $\encode{N \{V/x\}}_u^r$. The key steps involve
    unfolding the encoding of $V$, performing the substitution via links,
    and using the bisimilarity laws to clean up the resulting process.

    For the (Force)-rule, where $\Force (\Thunk M) \rightarrow M$, we
    unfold the encoding of force and thunk. The encoding of $\Force
    (\Thunk M)$ is:
    \begin{align*}
        \encode{\Force (\Thunk M)}_u^r = &(\nu a, b)(\encode{\Thunk
        M}_a^b \ | \ a(y).\fout{y}{(u',r')}.(u' -> u | r' -> r)) \\
        = &(\nu a, b)(\fout{a}{(y)}.!y(u,r).\encode{M}_u^r \ |
        \ a(y).\fout{y}{(u',r')}.(u' -> u | r' -> r))
    \end{align*}
    This reduces via communication on channel $a$ to a process where the
    thunk is unlocked, and the resulting process is bisimilar to
    $\encode{M}_u^r$. The reduction sequence involves unfolding the
    replication and links, and then using the bisimilarity laws to show
    that the resulting process matches the encoding of $M$.

    For the contextual rules (App-2) and (Bind-2), where $M \rightarrow
    M'$, the proof follows by induction. We use the induction hypothesis
    to show that $\encode{M}_u^r$ reduces to a process bisimilar to
    $\encode{M'}_u^r$. For (App-2), we unfold the encoding of the
    application and use the induction hypothesis to show that the
    reduction of $M$ can be extended to the full application. For
    (Bind-2), we similarly use the induction hypothesis to show that the
    reduction of $M$ in the bind construct results in a process bisimilar
    to the encoding of $M' \bind \lambda x.N$.
\end{proof}

\begin{proof}[Proof of completeness \eqref{complete}]
    The proof of completeness proceeds
    by structural induction on the encoded term $M$.
    Here we focus on the case where $M$ is an application, i.e., $M = M'
    \ V'$, and sketch the proofs for the remaining cases.

    We begin with the encoding of $M' \ V'$:
    \begin{align*}
        \encode{M' \ V'}_u^r = &(\nu a, b, c,
        d)(a(e).c(x).\fout{e}{(u',r',x')}. (u' -> u | r' -> r | x' -> x)
        \\ & | \ \encode{M'}_a^b\  | \ \encode{V'}_c^d)
    \end{align*}

    For this process to reduce, there are two possibilities:
    \begin{enumerate}
        \item \textbf{Internal reduction in $\encode{M'}_a^b$:} If
            $\encode{M'}_a^b$ performs an internal $\tau$-transition, by
            the induction hypothesis, it will eventually reach a process
            $P'$ that is weakly bisimilar to the encoding of
            some CBPV term $\encode{N}_a^b$, without having any barbs.
            Thus, the entire process $\encode{M' \ V'}_u^r$
            will similarly reduce to a state bisimilar to $\encode{N
            \ V'}_u^r$ without external communication.

        \item \textbf{Communication with $a(e)$:} If $\encode{M'}_a^b$
            can output on channel $a$, then by inspection of the encoding
            rules, $M'$ must be an abstraction, i.e., $M' = \lambda
            x.M''$. In this case, the reduction proceeds as follows:

            The input $a(e)$ communicates with $\encode{\lambda
            x.M''}_a^b =
            \bout{a}{e}.e(u,r,x).\encode{M''}_u^r$, resulting in:
            \begin{align*}
                (\nu a, b, c, d)(&e(u,r,x).\encode{M''}_u^r
                    \\ & | \ \fout{e}{(u',r',x')}.(u' -> u | r' -> r | x' -> x)
                \\ & | \ \encode{V'}_c^d)
            \end{align*}

            This further reduces through a series of $\tau$-transitions to:
            \begin{align*}
                (\nu y)(\encode{M''}_u^r \{y/x\} | \encode{y := V'})
            \end{align*}

            By \autoref{lem:value-encoding1}, this process is weakly
            bisimilar to $\encode{M'' \{V'/x\}}_u^r$, which corresponds to
            the reduction $(\lambda x.M'') \ V' \rightarrow M''
            \{V'/x\}$ in CBPV.

            Crucially, in all intermediate steps, the channel $e$ remains
            restricted, so the process cannot communicate with its
            surroundings until it reaches a state bisimilar to an
            encoding of a CBPV term.
    \end{enumerate}

    In both cases, we have shown that $\encode{M' \ V'}_u^r$ reduces to a
    process bisimilar to the encoding of a CBPV term, without external
    communication, thus proving completeness for applications.

    For the remaining cases:
    \begin{itemize}
        \item \textbf{Force:} If $M = \Force V'$, the encoding sets up a
            communication that either unlocks a thunk (if $V' = \Thunk
            M''$) or forwards a variable (if $V' = x$). In both cases,
            the reduction sequence eventually reaches a process bisimilar
            to $\encode{M''}_u^r$ or the encoding of the value that $x$
            refers to, respectively.

        \item \textbf{Return:} If $M = \Return V'$, the encoding simply
            swaps the handles, and the process reduces directly to a
            state bisimilar to $\encode{V'}_r^u$, which corresponds to
            the terminal state of $\Return V'$.

        \item \textbf{Bind:} If $M = M' \bind \lambda x.N'$, the encoding
            sets up a communication channel between $\encode{M'}_a^b$ and
            the continuation $b(x).\encode{N}_u^r$. By the inductive
            hypothesis, $\encode{M'}_a^b$ reduces to a process bisimilar
            to $\encode{\Return V}_a^b$ for some value $V$. This then
            communicates with the continuation to produce a process
            bisimilar to $\encode{N \{V/x\}}_u^r$, matching the CBPV
            reduction $M' \bind \lambda x.N' \rightarrow N \{V/x\}$.
    \end{itemize}

    In all cases, the process cannot communicate with its surroundings
    until it reaches a state bisimilar to an encoding of a CBPV term.
\end{proof}

\section{Gorla's properties of encodings}\label{sec:gorla}
In \cite{gorla2010towards}, Daniele Gorla presents five properties to
evaluate the quality of encodings between process calculi.
The properties have been used in various works in the field to establish
the quality of encodings \cite{paulus2021non}.
These properties are also relevant for our encoding, even if CBPV is not a
process calculus of this kind, and we here formulate a version of
Gorla's properties in \autoref{def:prop_of_encodings}.

We let $M \mapsto^\omega$ denote divergence, i.e. that $M$ has an
infinite reduction sequence and let $P ->^\omega$ denote the same
property for processes.

For us to be able to define all of the properties, we also need to
define what it means for a term to be successful.
For a \cbpv term, we define this to be a value.
In the \ipi, a successful term is one that
has an outgoing barb on the handle $u$ to a pointer $x$, and having a
subprocess $\encode{x := V}$, that is not restricted on $x$.

\begin{definition}[Properties of encodings]
    \label{def:prop_of_encodings}
    Let $u,r$ be distinct and fresh in the corresponding term,
    then an encoding $\encode{\cdot}_u^r$ of \cbpv in the \ipi,
    should satisfy the following:

    \begin{enumerate}
        \item (Compositionality) An encoding $\encode{\cdot}_u^r$ is
            compositional if, for every term constructor $o$ of terms
            in \cbpv, there exists a context $C$ and a set of names
            $N = \{n_1, \dots n_m\}$, such that $\encode{o(M_1,
            \dots, M_k)}_u^r = C[ \encode{M_1}_{n_1}^{n_2} ; \dots
            ; \encode{M_k}_{n_{m-1}}^{n_m}]$.

        \item (Name invariance) An encoding $\encode{\cdot}_u^r$
            is name invariant, if, for every term $M$, and every
            substitution of variables $\sigma$ in \cbpv, we have
            a corresponding substitution $\sigma'$ in the \ipi,
            such that $\encode{\sigma(M)}_u^r \approx
            \sigma'(\encode{M}_u^r) $.

        \item (Operational correspondence) An encoding
            $\encode{\cdot}_u^r$ satisfies operational correspondence if it is:
            \begin{itemize}
                \item (Sound): For all $M \Mapsto N$, there exists a
                    $P$ such that $\encode{M}_u^r =>
                    P$ and $P \approx \encode{N}_u^r$.
                \item (Complete):  For all $P$ where $\encode{M}_u^r
                    => P$, there exists an $N$ such that $M \Mapsto N$
                    and $P => P' $ and $P' \approx \encode{N}_u^r$
            \end{itemize}

        \item (Divergence reflection) An encoding
            $\encode{\cdot}_u^r$ reflects divergence, if for every
            $M$ where $\encode{M}_u^r ->^\omega$, it holds that $M
            \mapsto^\omega$.

        \item (Success sensitiveness) An encoding
            $\encode{\cdot}_u^r$ is success sensitive if, for every
            $M$, it holds that $M \Mapsto V$ if and only if $\exists
            y.\encode{M}_u^r => P$ and $P \overset{\fout{u}{v}}{->} P'$.
    \end{enumerate}
\end{definition}

We now proceed with a proof sketch for each criterion,
proving that our encoding satisfies Gorla's criteria.

\paragraph{Compositionality} Our encoding is compositional. For every
term constructor $o$ of terms
in \cbpv, there exists a context $C$ and a set of names
$N = \{n_1, \dots n_m\}$, such that
\[
    \encode{o(M_1, \dots, M_k)}_u^r = C[ \encode{M_1}_{n_1}^{n_2} ; \dots
    ; \encode{M_k}_{n_{m-1}}^{n_m}].
\]
This follows directly from the definition of our encoding
(\Cref{def:ipi-encoding}), where each constructor is
encoded as a process context surrounding the encodings of its
subterms. For example, the encoding of an application $\encode{M
\ V}^r_u$ is defined as a parallel composition of the encodings
of $M$ and $V$ within a restricted context.

\paragraph{Name invariance} Our encoding is name-invariant. For
any CBPV term $M$ and substitution $\sigma$ of variables in CBPV,
there exists a corresponding substitution $\sigma'$ in the \ipi
such that $\encode{\sigma(M)}_u^r \approx
\sigma'(\encode{M}_u^r)$. This holds because our encoding uses
fresh names for internal communication (e.g., $a, b, c, d$ in the
encoding of applications) and preserves the structure of free
variables. The handles $u$ and $r$ are treated uniformly, and
substitutions in CBPV translate to name substitutions in the \ipi
without altering the behavioural equivalence of the encoded process.

\paragraph{Operational correspondence} Our encoding satisfies
operational correspondence, which consists of two sub-properties:
soundness and completeness, as proven in \autoref{the:opcop}.

\paragraph{Divergence reflection}
To prove that our encoding satisfies divergence reflection, we prove
the contrapositive: if $M \not\mapsto^\omega$, then $\encode{M}_u^r
\not\rightarrow^\omega$. If $M$ does not diverge, it reduces to a
terminal value in $n$ steps. We show that $\encode{M}_u^r$ reduces to
a final process within a bounded number of steps. From the
completeness proof, we know that no infinite reductions are
introduced; each process terminates in finitely many steps to a
process weakly bisimilar to an encoding of a term. The soundness
proof shows that each reduction in CBPV can be simulated by a finite
number of steps in the \ipi. While each use of
\autoref{lem:value-encoding1} may hide an extra reduction (due to
introduced links), the outermost level requires at most 4 reductions
to match a CBPV reduction, with future reductions potentially
requiring up to 1 additional step. For terms like $\Force x$, there
are 2 reductions in the \ipi even though $n=0$. Accounting for these,
we bound the number of \ipi reductions to reach a final process by
$(4 + n) \cdot n + (n + 2)$, where $n$ is the number of CBPV
reductions. This establishes that $\encode{M}_u^r \rightarrow^\omega$
implies $M \mapsto^\omega$.

\paragraph{Success sensitiveness} Our encoding is
success-sensitive. A CBPV term $M$ reduces to a value $V$ if and
only if $\encode{M}_u^r$ reduces to a process that can output a
pointer on the application handle $u$. Specifically, $M \Mapsto
\Return V$ if and only if $\exists y.\encode{M}_u^r \Rightarrow
P$ and $P \overset{\fout{u}{y}}{->} P'$. By inspection
of the encoding, this is indeed the case: in all other scenarios,
either restrictions prevent sub-processes from outputting on the $u$
handle, or such an output is behind a prefix. Furthermore, the
soundness and completeness proofs demonstrate that an encoding only
reduces to a process weakly bisimilar to the encoding of a value if
the original term reduces to a value.

\section{Correspondence with the original encodings by
Milner}\label{sec:milner}
In \cite{FuncAsProc}, Milner encodes both \cbv and \cbn in the
\picalc. We do not claim that our encoding reproduces those processes
syntactically, but there is a close behavioural correspondence once
Levy's encodings into \cbpv are composed with our encoding into the
\ipi. In particular, the variable and abstraction clauses line up
closely in both the \cbn and \cbv cases, while the extra handle
structure of our \ipi translation explains the remaining mismatch.

For reference, Milner's direct encodings are as follows.
\begin{definition}[Milner's encoding of the \cbn \lamcalc]
    \label{def:milner-cbn}
    \begin{align*}
        \mathcal{L}\encode{x}_u &= \fout{x}{u} \\
        \mathcal{L}\encode{\lambda x.M}_u &=
        u(x).u(q).\mathcal{L}\encode{M}_q \\
        \mathcal{L}\encode{M \ N}_u &=
        (\nu q)(\mathcal{L}\encode{M}_q \mid
            \fout{q}{x}.\fout{q}{r}.(!x(s).\mathcal{L}\encode{N}_s \mid
        \fout{r}{u}))
    \end{align*}
\end{definition}
\begin{definition}[Milner's encoding of the \cbv \lamcalc]
    \label{def:milner-cbv}
    \begin{align*}
        \mathcal{E}\encode{x}_p &= \fout{p}{x} \\
        \mathcal{E}\encode{\lambda x.M}_p &=
        (\nu y)(\fout{p}{y} \mid !y(x,q).\mathcal{E}\encode{M}_q) \\
        \mathcal{E}\encode{M \ N}_p &=
        (\nu q)(\mathcal{E}\encode{M}_q \mid q(f).(\nu
        r)(\mathcal{E}\encode{N}_r \mid r(v).\fout{f}{v,p}))
    \end{align*}
\end{definition}

The similarities can be seen most clearly in the variable cases. For
\cbn, Milner's
encoding forwards the variable directly on the result channel, whereas
our double encoding first forces the variable through a CBPV thunk and
then exposes it on the two handles used by our \ipi encoding. After the
intermediate reductions, the resulting process has the same shape as
Milner's direct encoding, up to the extra handle.

For instance, the \cbn variable case gives
\[
    \encode{\ \mathcal{N}\encode{x} \ }_u^r = \encode{\Force x}_u^r
    \approx (\nu s)(\fout{x}{s} \mid \fout{s}{u}.\fout{s}{r}),
\]
which is the same direct forwarding pattern as Milner's encoding, but
with the additional handle used by our \ipi translation.

The same pattern appears for \cbv. Variables are still passed through
with minimal change, but abstractions acquire the additional thunk and
return structure introduced by Levy's encoding of \cbv into \cbpv. The
resulting \ipi process still follows Milner's pointer-passing shape,
but with the extra structure required by the intermediate CBPV layer.

For \cbv, the variable case is even closer:
\[
    \encode{\ \mathcal{V}\encode{x} \ }_u^r = \encode{\Return x}_u^r
    = \encode{x}_r^u,
\]
so the only difference from the direct Milner-style variable encoding
is that the intermediate translation uses the second handle. By
contrast, abstractions are necessarily larger because
\[
    \mathcal{V}\encode{\lambda x.M} = \Return \Thunk \lambda
    x.\mathcal{V}\encode{M},
\]
so the resulting \ipi term reflects the additional thunking and return
steps introduced by the CBPV layer.

Thus the composition of Levy's encodings with ours,
does not lead to literal process equality with Milner's encodings.
Rather, it is an explicit correspondence at
the level of behaviour.
The direct encodings and the CBPV route lead to
processes that behave in closely related ways, and the remaining
differences are explained by the intermediate translation.

\section{Conclusion}\label{sec:conclusion}
In this section, we summarize the results of our work and discuss
future work, that could follow the results presented in this paper.

\subsection{Results}
We have presented an encoding of a reduced version of
\cbpv in the \ipi, and proven that this encoding is both sound and
complete. Our encoding demonstrates that the \ipi is expressive enough to
capture \cbpv, unifying call-by-value and call-by-name in a single
process calculus framework. Further, it simplifies formal reasoning
due to \ipi's clean bisimulation theory.

We adapted Gorla's properties \cite{gorla2010towards} for a good
encoding to fit within the context of \cbpv,
and proved that our encoding satisfies these properties.
This means that our encoding closely simulates the behaviour of \cbpv,
with both divergence and termination.

Lastly, when composing with Levy's encoding \cite{Levy1999} of \cbn
and \cbv in \cbpv,
with our encoding of \cbpv in \ipi, there seems to be a behavioural
correspondence with the encodings introduced by Milner in
\cite{FuncAsProc}. Meaning, if we instead encode \cbv or \cbn to
\cbpv, and then use our encoding to encode in the \ipi, we would
reach a process that behaves similarly to the process obtained by
directly encoding \cbv or \cbn in the $\pi$-calculus.




\subsection{Future work}
Part of the reason for using \ipi was its relationship with formalizations,
especially when using de Bruijn indices.
Future work would include a formalization of the current results.
In the extended work we have already begun to formalize the results
in Rocq. \cite{github}
The formalization is still in the early stages;
many of the skeletons of the proofs have been made and proven,
though with a dependency on a lot of lemmas that still remain to be proven.

Another approach to extend the work in this paper could be to extend
our encoding, to also include more of the original constructs in
Levy's \cbpv. These constructs allow richer variants \cbn and \cbv to
be encoded in the \cbpv, and then with an extended encoding of the
\cbpv, a unified encoding of these extended paradigms could then be
made in the \ipi.




One could also look into typing our encoding. We suspect that there
is a possible correspondence between the type system of \cbpv, and a
receptiveness type system for the \picalc, such as the one presented
in \cite{SANGIORGI1999457}, as well as a polyadic type system. We
believe this, since the places where there would be multiple outputs on the
same channel, is in cases such as $\encode{V \ V'}_u^r$, which would also be
ill-typed in \cbpv.

Lastly, a nice property of an encoding is also that it preserves
equivalence. In \cite{rizkallah2018formal}, they present a formal
equational theory for \cbpv. We conjecture that if two \cbpv
terms $M,N$ are bisimilar, then $\encode{M}_u^r \approx
\encode{N}_u^r$. However, we leave it as future work to actually prove
that this holds.

\bibliographystyle{eptcs}
\bibliography{generic}
\end{document}